\documentclass[a4paper,USenglish,cleveref,autoref,thm-restate]{lipics-v2021}
\usepackage{booktabs}
\usepackage{xcolor}
\usepackage{graphicx}
\usepackage{enumitem}
\usepackage{placeins}

\newcommand{\RR}{\mathbb{R}}
\newcommand{\ZZ}{\mathbb{Z}}

\newcommand{\Phimap}{\Phi}
\newcommand{\Vol}{\operatorname{vol}}
\newcommand{\relint}{\operatorname{relint}}
\newcommand{\conv}{\operatorname{conv}}
\newcommand{\diam}{\operatorname{diam}}
\newcommand{\Lin}{\mathcal{L}_0}
\newcommand{\Aff}{\mathcal{L}}

\title{Sampling from Secondary Polytopes}
\author{Apostolos Chalkis}{GeomScale}{tolis.chal@gmail.com}{https://orcid.org/0000-0002-4628-1907}{}
\author{Vissarion Fisikopoulos}{National and Kapodistrian University of Athens, Greece \and GeomScale}{vfisikop@di.uoa.gr}{https://orcid.org/0000-0002-0780-666X}{}
\author{Elias Tsigaridas}{Inria Paris and IMJ-PRG, Sorbonne Universit\'e, France \and GeomScale}{elias.tsigaridas@inria.fr}{https://orcid.org/0009-0003-5015-3988}{}
\authorrunning{A. Chalkis, V. Fisikopoulos, and E. Tsigaridas}
\Copyright{Apostolos Chalkis, Vissarion Fisikopoulos, and Elias Tsigaridas}
\supplementdetails{Software}{https://github.com/vissarion/sampling_fiber_polytopes}
\hideLIPIcs
\nolinenumbers

\begin{document}
\maketitle

\begin{abstract}
The secondary polytope $\Sigma(A)$ of a configuration $A$ of $m$ points in $\RR^d$ encodes the regular triangulations of $A$ at its vertices. For a lattice configuration, the GKZ realization, that assigns volume one to a unimodular simplex in the affine lattice generated by $A$, is the Newton polytope of the principal $A$-determinant. An explicit vertex description can be exponentially large.

We sample from $\Sigma(A)$ and approximate its volume without enumerating its vertices. Linear optimization over $\Sigma(A)$ requires a single regular-triangulation computation. For fixed $d$ and rational $A$, the reduction of Grötschel, Lovász and Schrijver gives preprocessing of polynomial bit complexity. After rounding, hit-and-run with exact continuous draws achieves total-variation error $\delta$ with a number of real operations and rational membership queries polynomial in $m$ and $\log(1/\delta)$. Volume approximation has randomized polynomial bit complexity by the algorithm of Dyer, Frieze and Kannan. We show that $n+1$ oracle answers certify an inner ball, where $n=\dim\Sigma(A)$, and, for lattice configurations, give an explicit lower bound on its radius.

Our open-source implementation realizes random walks on $\Sigma(A)$ using Wolfe’s minimum-norm-point method for separation. We compute support bounds exactly and use numerical tolerances for membership. Cached vertices suffice to answer most queries in our tests. We validate the implementation against exact centroids, halfspace masses, symmetries and volumes. For convex polygons, the sampler reaches an effective sample size of $1000$ before \texttt{TOPCOM} has listed the triangulations from secondary-polytope dimension $9$ on ($4$\,s against $7$\,s for the $12$-gon). We sample secondary polytopes with up to $1.3\cdot10^{26}$ vertices. Against Orevkov's exact volumes for equally spaced collinear points, six
of ten estimates were within $10\%$ at dimension $28$, and three of ten
at dimension $38$.
\end{abstract}

\section{Introduction}
\label{sec:intro}

Let $A=\{a_1,\ldots,a_m\}\subset\RR^d$ be a set of points that affinely span $\RR^d$. 
The \emph{secondary polytope}
$\Sigma(A)\subset\RR^m$, introduced by Gelfand, Kapranov and Zelevinsky~\cite{GeKaZe94}, is a
polytope of dimension $n=m-d-1$ whose vertices are the regular triangulations of $A$ and whose
edges are the flips between them. 
For a lattice configuration, the GKZ realization that assigns volume one to a unimodular simplex
in the affine lattice generated by $A$, is the Newton polytope of the
principal $A$-determinant~\cite[Ch.~10, Thm.~1.4]{GeKaZe94}.
The secondary polytope specializes to an associahedron for a convex polygon and to a
combinatorial cube for points on a line.

The obstacles to computing efficiently with $\Sigma(A)$ are its description and its number of vertices: a
convex $N$-gon has $\mathrm{Cat}(N-2)$ vertices, about $10^{26}$ for $N=50$, and in general no
inequality description of $\Sigma(A)$ is known. 
Consequently, to handle such polytopes, existing software enumerates the vertices: \texttt{TOPCOM}~\cite{Rambau:TOPCOM-ICMS:2002}
and its parallel variant \texttt{mptopcom}~\cite{JordanJoswigKastner18} list the triangulations by
flips and \texttt{respol}~\cite{efkp-oracle-ijcga-13} lists the vertices of $\Sigma(A)$ through an
optimization oracle. Such enumerations take time at least proportional to the number of vertices.

What can we compute about $\Sigma(A)$ without enumeration(s)? 
Our answer is random points and its volume. Besides their theoretical interest, these computations have practical uses.

Barycentric discretization is used to bound expected recourse in stochastic programming~\cite{MaggioniPflug19},
see also~\cite{Forcier22,fgl-slp-24}. Suppose the uncertainty $\xi$ is uniformly distributed on the full-dimensional polytope $C=\conv(A)\subseteq\mathbb{R}^d$. The rescaled secondary polytope $\Sigma(A)/((d+1)\Vol(C))$ is exactly the set of scenario probability vectors $(\Pr[Y=a_i])_{i=1}^m$ obtainable by rounding $\xi$ to a random point $Y\in A$ with $\mathbb{E}[Y\mid\xi]=\xi$~\cite[Ch.~7, Thm.~1.12]{GeKaZe94}. For a fixed first-stage decision whose recourse cost is convex in $\xi$, each such discretization gives an upper bound on expected recourse. In two-stage capacity planning under uncertain demand, for example, uniform samples from this weight polytope would estimate the fraction of admissible scenario weightings under which one capacity plan has lower expected total cost than another. This fraction measures how sensitive the comparison is to the choice of discretization.

In computational algebraic geometry, 
consider $P$ to be the secondary polytope of a lattice configuration
in integral GKZ coordinates and $\Lambda_P$ to be the lattice generated by the differences of the
lattice points of $P$. 
Then, the projective toric variety defined by these points has degree
$n!\Vol_{\Lambda_P}(P)$, where $\Vol_{\Lambda_P}$ assigns volume one to a fundamental cell of
$\Lambda_P$~\cite[Prop.~13.26]{MichalekSturmfels21}. 
For this lattice, estimates on the volume (based on sampling)
provide approximations of the degree of the variety without enumerating the regular triangulations.

\medskip

Our starting point is classical. A cost vector $c\in\RR^m$ induces, through the lower faces of
the lifted points $(a_i,-c_i)$, a regular subdivision of $A$ and the GKZ vector of any
triangulation that refines it, using only points lifted onto those faces, maximizes $c$ over
$\Sigma(A)$~\cite{GeKaZe94,BilleraSturmfels92,ziegler:lectures}. 
Thus, a single regular-triangulation computation solves a linear optimization query
over $\Sigma(A)$. For fixed $d$, this computation has polynomial bit complexity for rational inputs.
The GKZ vectors have polynomial encoding length, so $\Sigma(A)$ is a well-described
rational polytope~\cite{Grotschel88}. We use this property for separation and rounding
without enumerating the vertices.

\subparagraph{Our contributions.}
\begin{enumerate}[leftmargin=*,label=(\arabic*)]
  \item \emph{Implementation and experiments} (\cref{sec:experiments}). We present an open-source sampler and
        volume estimator that use only the optimization oracle, which lifts $A$ itself; an oracle call 
     is $3$ to $30$ times faster than with the Cayley encoding  of~\cite{efkp-oracle-ijcga-13}. The sampler is validated
        against exact centroids, halfspace masses and symmetry identities on $19$ instances, and compared with exact volumes up to $n=38$.
        It reaches an effective sample size of $1000$ before
        \texttt{TOPCOM} has listed the vertices from $n=9$ on convex polygons and $n=16$ on collinear points and samples far beyond enumeration: on the $50$-gon, with $1.3\cdot10^{26}$ 
     vertices, this takes $2.7$ hours, where \texttt{TOPCOM} would need about $5\cdot10^{15}$ years for vertex enumeration; it also reaches grids and random configurations whose numbers of triangulations are unknown.
  \item \emph{Membership tests from linear optimization}
      (\cref{sec:practice}).
      We use Wolfe's minimum-norm-point method~\cite{Wolfe76} to test
      whether a proposed point lies in $\Sigma(A)$. Each optimization
      call gives a supporting inequality with an exactly computed
      bound. A proposal that violates this inequality can be rejected
      before the projection converges. We reuse GKZ vectors and
      supporting inequalities across walk steps to reduce the number
      of new triangulation computations. In our tests, Wolfe's method rarely hit its iteration cap;
      away-step Frank--Wolfe hit it on most of the queries reaching it, already on the $12$-gon ($n=9$).  	
  \item \emph{Complexity of sampling and volume} (\cref{sec:theory}).
        For fixed $d$ and rational $A$, we compute a rational affine rounding of $\Sigma(A)$ in polynomial bit complexity.
        With exact continuous draws, the random walk achieves total-variation error $\delta$
        with a number of real operations and rational membership queries polynomial
        in $m$ and $\log(1/\delta)$ (\cref{thm:main}). Volume approximation has
        randomized polynomial bit complexity (\cref{cor:volume}). For lattice inputs,
        \cref{lem:lattice} bounds the radius of the starting simplex from below
        by $1/((n+1)(d!)^nD^{n-1})$, where $D$ is its longest edge.
        On our $27$ instances, $R/\rho_{\rm simp}\le1150$.
\end{enumerate}

\subparagraph{Related work.}
Sampling a convex body given by a membership or separation oracle is a classical problem:
we refer to~\cite{LV06,LovaszVempala07} for rapid mixing of the
ball walk and of hit-and-run and to~\cite{DyerFriezeKannan91,LovaszSimonovits93} for  randomized volume algorithms; the equivalence of optimization and
separation is due to Gr\"otschel, Lov\'asz and Schrijver~\cite{Grotschel88}, who also show that
for well-described polytopes optimization yields strong separation, the affine hull and a
relative-interior point in polynomial time~\cite[Thm.~(6.4.9), Sect.~6.5]{Grotschel88}. Emiris et
al~\cite{efkp-oracle-ijcga-13} used lifting-based oracles to compute secondary and resultant
polytopes by enumeration, starting, as we do, from the affine hull and a full-dimensional simplex
found with the oracle~\cite[Sect.~3]{efkp-oracle-ijcga-13}, Emiris, Fisikopoulos, and
G\"artner~\cite{EFG13} estimated volumes of polytopes given by such oracles with random walks.
We enhance these approaches with the computation of a certified inner ball and a separation routine fast enough to be suitable for a Markov chain. 
Enumeration of regular triangulations is studied
in~\cite{Michiels97enumeratingregular,enum_reg,LoRaSa08,JordanJoswigKastner18}.
A different line of work samples triangulations, that is the vertices of
$\Sigma(A)$, by Markov chains whose moves are flips. For a convex $m$-gon, the
flip walk has mixing time $\widetilde O(m^2)$~\cite{AlevFrishbergSarantisTetali26},
improving earlier bounds~\cite{McShineTetali97,EppsteinFrishberg23}, and lower
bound $\Omega(m^{3/2})$~\cite{MolloyReedSteiger97}. Caputo, Martinelli,
Sinclair, and Stauffer~\cite{CMSS15} study weighted flips on lattice triangulations.
For planar point sets, uniform sampling of full triangulations takes $O(m^2 2^m)$
preprocessing and $O(m^2)$ per draw~\cite{AlvarezSeidel13}. In higher dimensions
the flip graph of all triangulations may be disconnected~\cite{Santos00}. These chains target a distribution on the
vertices of $\Sigma(A)$; we target the uniform distribution on $\Sigma(A)$ itself, the one that
volume computation needs. Our oracle also yields random triangulations, namely $T_c$ for a random
direction $c$, but with probability the normalized solid angle of its secondary cone, not
uniformly.

This preference for larger secondary cones also arises in height-based
sampling of fine regular star triangulations (FRSTs). These triangulations
are used to construct Calabi--Yau threefolds from the four-dimensional
reflexive polytopes classified by Kreuzer and Skarke~\cite{KreuzerSkarke00}.
Demirtas, McAllister, and Rios-Tascon~\cite{DMR20} found that sampling
heights favored triangulations associated with larger regions of height
space. They combined the height walk with random flips to reduce this bias.
They also bounded the number of FRSTs in the Kreuzer--Skarke list by
$1.53 \cdot 10^{928}$ by counting possible integer GKZ vectors in a
containing simplex. A volume-based bound uses the intrinsic dimension
of the secondary polytope. Let $P$ be the secondary polytope in integral
GKZ coordinates and let $D$ be a fundamental parallelepiped of the
integer lattice in its direction space. The translates $x+D$ for
$x\in P\cap\ZZ^m$ have disjoint interiors and lie in $P+D$, so
$
  \#(P\cap\ZZ^m) \le \frac{\Vol(P+D)}{\Vol(D)}.
$
The support function of $P+D$ is the sum of those of $P$ and $D$,
so the same oracle approach applies. The more recent bound of
$10^{296}$ counts diffeomorphism classes of Calabi--Yau
threefolds~\cite{MOS26}.

\section{Preliminaries}
\label{sec:prelim}

A \emph{lifting} $w\in\RR^m$ of $A$ induces a \emph{regular subdivision};
its cells are the
projections of the lower facets of $\conv\{(a_i,w_i)\}\subset\RR^{d+1}$.
For an affine lifting, the regular subdivision has a single maximal cell, $\conv(A)$.
A regular subdivision
all of whose cells are simplices is a \emph{regular triangulation}. The \emph{GKZ vector} of a
triangulation $T$ of $A$ is $\Phimap_T\in\RR^m$ with
$(\Phimap_T)_i=\sum\{\Vol(\sigma):\sigma\in T,\ a_i\text{ a vertex of }\sigma\}$, and the \emph{secondary polytope}
is $\Sigma(A)=\conv\{\Phimap_T: T \text{ a triangulation of } A\}$. It has dimension $n=m-d-1$,
its vertices are the GKZ vectors of the regular triangulations, and its edges correspond to
flips~\cite{GeKaZe94}. Write $V=\Vol\conv(A)$.

\begin{proposition}[optimization oracle; \cite{GeKaZe94,BilleraSturmfels92,ziegler:lectures}, see also~\cite{efkp-oracle-ijcga-13}]\label{prop:opt}
For $c\in\RR^m$, call $a_i$ \emph{marked} if $(a_i,-c_i)$ lies on a lower face of
$\conv\{(a_j,-c_j)\}$. The GKZ vector of any triangulation that refines the regular subdivision
induced by the lifting $-c$ and has only marked points as vertices maximizes $c^Tx$ over
$\Sigma(A)$. For fixed $d$ and rational $A$ and $c$, a maximizing GKZ vector
is computed exactly in bit complexity polynomial in $m$ and the binary encoding
lengths of $A$ and $c$.
\end{proposition}

We call this the \emph{optimization oracle} $\mathcal O$; a proof appears in
\cref{app:proofs}. Every GKZ vector satisfies $\mathbf 1^T\Phimap_T=(d+1)V$ and
$\sum_i(\Phimap_T)_ia_i=(d+1)\int_{\conv(A)}x\,dx$.
So $\Sigma(A)$ lies in an affine subspace
$\Aff$ of dimension $n$, with direction space $\Lin$, and is full-dimensional in it. Since
$\Sigma(A)$ has measure zero in $\RR^m$,
every walk takes place in coordinates on $\Aff$.
We fix a basis
$U\in\RR^{m\times n}$ of $\Lin$ which is orthonormal in practice
and rational in our analysis.
We also consider a point
$x_0\in\relint\Sigma(A)$ and $Q=\{y\in\RR^n:x_0+Uy\in\Sigma(A)\}$.
If $U^+$ is a left inverse
of $U$ ($U^+=U^T$ if $U$ is orthonormal) and  $y=U^+(x-x_0)$,
then a cost $\gamma\in\RR^n$ on $Q$ is the cost
$(U^+)^T\gamma$ on $\Sigma(A)$
and $\mathcal O$ induces an optimization oracle $\mathcal O_Q$ for $Q$.
For $n=0$, one optimization call gives the unique point of $\Sigma(A)$,
whose intrinsic volume is $1$. We assume $n\ge1$ below.

\begin{lemma}[certified start]\label{lem:interior}
With at most $2n+1$ calls to $\mathcal O$ we obtain GKZ vectors $v_0,\ldots,v_n$ with
$\Lin=\mathrm{span}\{v_i-v_0\}$. Their barycenter $x_0$ lies in $\relint\Sigma(A)$ and the simplex
$S=\conv\{v_i\}\subseteq\Sigma(A)$ contains the ball of radius
$\rho_{\rm simp}=\min_ih_i/(n+1)$ around $x_0$ in $\Aff$, where $h_i$ is the altitude of $S$
from $v_i$.
\end{lemma}

\begin{lemma}[outer radius]\label{lem:outer}
Every GKZ vector lies in $[0,V]^m$.
So $\diam\Sigma(A)\le V\sqrt m=:R$ and
$B(0,\rho_{\rm simp})\subseteq Q\subseteq B(0,R)$ for orthonormal $U$; for a rational $U$ with left
inverse $U^+$, $B(0,\rho_{\rm simp}/\|U\|)\subseteq Q\subseteq B(0,\|U^+\|R)$.
\end{lemma}

The proofs are in \cref{app:proofs}.
The next section bounds the quantity $R/\rho_{\rm simp}$.

\section{Complexity of sampling and volume}
\label{sec:theory}

If $A$ is a set of points with rational coordinates, 
then let $L$ be the maximum bitsize of these rationals.
To round $Q$, we use an oracle and certified inner and outer radii.
The next lemma bounds the aspect ratio of the simplex used to initialize
the algorithm.

\begin{lemma}[inner radius]\label{lem:lattice}
Let $A\subset\ZZ^d$ and let $D$ be the longest edge of the simplex $S$ of \cref{lem:interior}. Then,
\[
  \rho_{\rm simp}\ \ge\ \frac{1}{(n+1)\,(d!)^n\,D^{\,n-1}},
  \qquad\text{so}\qquad
  \log\frac{R}{\rho_{\rm simp}}\ \le\ \log(n+1)+n\log(d!)+n\log\bigl(V\sqrt m\bigr).
\]
The latter bound, for fixed $d$, is polynomial in $m$ and the maximum coordinate bitsize $L$.
\end{lemma}

\begin{proof}
Every $d!\,\Vol(\sigma)$ is an integer, so the vectors $w_i=d!\,(v_i-v_0)$, $i=1,\ldots,n$, are
integral and linearly independent, and the Gram matrix $W^TW$ of $W=[w_1\cdots w_n]$ is a positive
definite integer matrix with $\det(W^TW)\ge1$. Hence
$\Vol_n(S)=\sqrt{\det(W^TW)}/(n!\,(d!)^n)\ge1/(n!\,(d!)^n)$. Each facet $F_i$ of $S$ is an
$(n-1)$-simplex with edges of length at most $D$, so $\Vol_{n-1}(F_i)\le D^{n-1}/(n-1)!$ by
Hadamard's inequality, and $h_i=n\Vol_n(S)/\Vol_{n-1}(F_i)\ge1/((d!)^nD^{n-1})$. The second bound
follows from $D\le R=V\sqrt m$ (\cref{lem:outer}) and $\log V\le d(L+1)\log2$.
\end{proof}

Clearing the denominators of $A$ by scaling it by $q$ scales $\Sigma(A)$ by $q^d$
and preserves $R/\rho_{\rm simp}$. For the bit algorithms, use the basis
$U=[v_1-v_0,\ldots,v_n-v_0]$ and the barycenter $x_0$ of \cref{lem:interior}.
The starting simplex in $Q$ is a translate of the standard simplex by
$-\mathbf 1/(n+1)$, so $r_0=1/[n(n+1)]$ is a rational inner radius.
Since $\Sigma(A)\subseteq[0,V]^m$, a rational outer radius is
$R_0=V(1+\sum_{ij}|(U^+)_{ij}|)$, with $V=\mathbf 1^T v_0/(d+1)$.
A rational left inverse $U^+$ is obtained by Gaussian elimination.
Both radii have polynomial bitsize.

\begin{theorem}[weak L\"owner--John ellipsoid~{\cite[Thm.~(4.6.1)]{Grotschel88}}]\label{thm:lj}
Let $K\subseteq\mathbb R^n$ be a convex body given by a weak separation
oracle and positive rational radii $r,R$. Suppose $K$ contains a ball
of radius $r$ and lies in $B(0,R)$. GLS computes an ellipsoid
$E(M,a)=\{x:(x-a)^TM^{-1}(x-a)\le 1\}$ satisfying
$E(M/(n(n+1)^2),a)\subseteq K\subseteq E(M,a)$.
For any fixed polynomial bound on the bitsize of an oracle reply
in terms of the bitsize of its query, the number of oracle calls,
the bitsize of each query, and the algorithm's own bit-operation
count are polynomially bounded in $n$ and the bitsizes of $r$ and $R$.
The cost of answering the queries is counted separately.
\end{theorem}

\begin{theorem}[sampling]\label{thm:main}
For fixed $d$, let $A$ have rational coordinates of bitsize at most $L$.
The deterministic preprocessing requires $\operatorname{poly}(m,L)$ bit operations.
Given $\delta\in(0,1)$, hit-and-run with exact continuous draws and chords
computed by rational membership queries outputs a point of $\Sigma(A)$
whose law is within $\delta$ in total variation of the uniform distribution
on $\Sigma(A)$.

Let $B=n\log(n+1)+\log(1/\delta)$. The walk takes $O(n^5B)$ steps
and makes $O(n^5B^2)$ rational membership queries in total. The number
of exact real arithmetic operations and comparisons is polynomial in
$n$ and $B$. Each query has binary encoding length $b=O(nB)$ 
and has bit complexity $\operatorname{poly}(m,L,b)$.
\end{theorem}

\begin{proof}[Proof sketch]
The rational optimization oracle yields exact membership at rational points
by the GLS reduction. GLS also gives a rational affine rounding with
radius ratio $O(n^{3/2})$. \Cref{lem:rounded} gives the walk length and
the number and precision of its queries. The inverse affine map preserves
total variation. Details are in \cref{app:proofs}.
\end{proof}

\begin{corollary}[volume]\label{cor:volume}
For fixed $d$, rational $A$, and rational $\varepsilon\in(0,1)$, we can compute
a rational $\zeta$ with $(1-\varepsilon)\Vol_n\Sigma(A)\le\zeta\le
(1+\varepsilon)\Vol_n\Sigma(A)$ with probability at least $3/4$ in randomized
bit complexity polynomial in $m$, $L$, $1/\varepsilon$, and the encoding length
of $\varepsilon$.
\end{corollary}

\begin{proof}
For $n<3$, $m\le d+3$, so we can enumerate the triangulations and compute
the volume of their GKZ hull to the requested precision. For $n\ge3$, use
the rational chart and radii above. By~\cite[Thm.~(6.4.9)]{Grotschel88},
strong optimization yields a strong separation oracle of polynomial bit complexity
for $Q$ at rational queries. Apply the discrete volume algorithm
of~\cite[Sects.~1.1--4]{DyerFriezeKannan91} with relative error
$\varepsilon/3$, using rational affine rounding. The algorithm makes
polynomially many grid queries of polynomial encoding length, and its
feasibility tests use the rational separation oracle.
Multiply its estimate by an approximation to $\sqrt{\det(U^TU)}$ with
relative error $\varepsilon/3$, computed in polynomial time.
This gives the required approximation to $\Vol_n\Sigma(A)$ with
probability at least $3/4$, since
$(1-\varepsilon/3)^2\ge1-\varepsilon$ and
$(1+\varepsilon/3)^2\le1+\varepsilon$.
\end{proof}

\section{Separation in practice}
\label{sec:practice}

The GLS reduction restarts the ellipsoid method for every query, while a Markov chain relies on 
millions of queries against the same body. In practice, we separate by projecting, using only $\mathcal O_Q$ and we run the ball walk;
the latter needs membership queries only and avoids the
$O(\log(R/\eta))$ queries per step of bracketing chords. This pays off: on the $19$ instances of
\cref{tab:e1}, hit-and-run with chords found by bisection needs $1.4$ to $2.1$ times fewer steps per
effective sample than the ball walk, but $4$ to $8$ times more time, and on a random configuration
with $d=3$, $m=14$, where bisection keeps meeting new vertices, $56$ to $77$ times more
(\cref{tab:ablation}). The gap persists at larger $n$: random-direction hit-and-run needs $2.0$ times
fewer steps per effective sample than the ball walk on the $20$-gon but $19$ times more time, and
$2.0$ times fewer steps but $4$ times more time on the $5\times5$ grid (medians over two chains per
walk on the $20$-gon, and over four ball-walk and two hit-and-run chains on the grid, each to an ESS
of at least $1000$). \Cref{thm:main} analyzes the GLS-based hit-and-run. We assess
the capped numerical implementation against exact values in \cref{sec:experiments}.
Throughout, $K=Q$.

\begin{lemma}[projection and self-certification]\label{lem:selfcert}
(i) If $y\notin K$ and $x^\star$ is the point of $K$ closest to $y$, then $\gamma=y-x^\star$
satisfies $\max_{x\in K}\gamma^Tx=\gamma^Tx^\star=\gamma^Ty-\|y-x^\star\|^2$.
(ii) For every $c$ and $s=\mathcal O_K(c)$, the halfspace $c^Tx\le c^Ts$ contains $K$; if
$c^Ts<c^Ty$, it separates $y$ from $K$.
\end{lemma}

Part (i) is first-order optimality of $\min_{x\in K}\frac12\|x-y\|^2$; part (ii) is immediate. Part
(ii) holds for \emph{every} $c$: a direction rounded to an integer vector before calling the oracle,
or perturbed off a wall of the secondary fan, still yields a valid halfspace. Only the speed of
the search depends on how well $c$ approximates the intended direction, never its correctness.

\begin{figure}[t]
  \centering
  \includegraphics[width=0.9\linewidth]{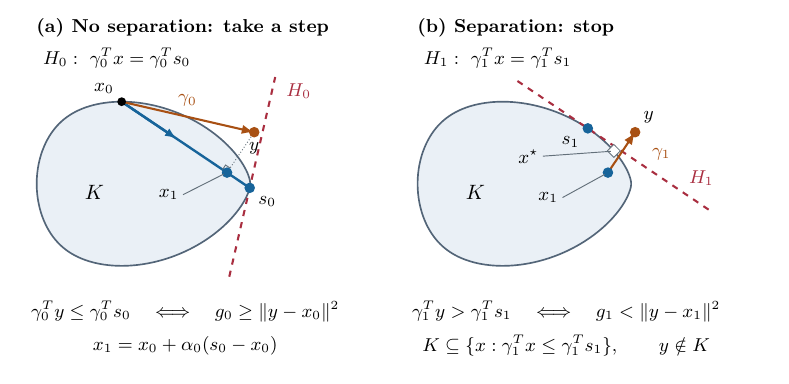}
  \caption{Separation from an optimization oracle. (a) The supporting hyperplane $H_0$ does not
    separate $y$ from $K$; the next iterate $x_1$ is the point of $[x_0,s_0]$ closest to $y$, the
    line-search step of Frank--Wolfe and the first step of the minimum-norm-point method, whose
    later steps project onto the simplex spanned by the corral. (b) The next supporting hyperplane
    separates $y$ from $K$, although $x_1$ has not reached the projection $x^\star$.}
  \label{fig:fw}
\end{figure}

\subparagraph{Conditional gradient.}
To decide $y\in K$, minimize $f(x)=\frac12\|x-y\|^2$ over $K$ by conditional
gradient~\cite{FrankWolfe56,Jaggi13}. At an
iterate $x_k\in K$ the linear subproblem $\min_{x\in K}\nabla f(x_k)^Tx$ \emph{is} the oracle,
$s_k=\mathcal O_K(\gamma_k)$ with $\gamma_k=y-x_k$, and the test $\gamma_k^Ts_k<\gamma_k^Ty$ of
\cref{lem:selfcert}(ii) is applied to every answer. Since
$\gamma_k^Ty-\gamma_k^Ts_k=\|y-x_k\|^2-g_k$ with $g_k=\gamma_k^T(s_k-x_k)$ the Frank--Wolfe gap,
the test fires exactly when the remaining possible progress $g_k$ drops below the remaining
squared distance: separation can be certified long before the projection converges
(\cref{fig:fw}). If $y\in K$ the test never fires, since $y$ competes in the maximum; this needs no
tolerance. Classical Frank--Wolfe moves $x_{k+1}$ along $[x_k,s_k]$ and, with exact line search and exact optimization, certifies separation of
an exterior point in $O(1+\diam(K)^2/\mathrm{dist}(y,K)^2)$ calls~\cite[Thm.~2]{Jaggi13}.
This is a bound for one query. It increases as the query approaches the boundary.

\subparagraph{Wolfe's minimum-norm-point method.}
We exploit Wolfe's algorithm~\cite{Wolfe76}, which has the same subproblem and a different
update. It keeps a \emph{corral}: at most $n+1$ affinely independent oracle answers of which $x_k$
is a convex combination. A major cycle adds $s_k$; minor cycles replace $x_k$ by the point of the
affine hull of the corral closest to $y$, a linear system of size at most $n+2$, and when that point
is not a convex combination they move towards it until a weight vanishes and drop the corresponding
vertex. In exact arithmetic the method reaches $x^\star$ after finitely many major
cycles~\cite{Wolfe76} and converges linearly over a polytope~\cite{LacosteJulienJaggi15}.
The exact method can take exponentially many cycles on general polytopes with
either minimum-norm or linear-optimization insertion~\cite{DeLoeraHaddockRademacher20,DisserMosis26}. If
$y\notin K$, at $x^\star$ the oracle answer for $y-x^\star$ fires the test by
\cref{lem:selfcert}(i); if $y\in K$, the iterate reaches $y$ once the corral's simplex contains it,
and $y$ is then a convex combination of at most $n+1$ GKZ vectors.
An integral cost gives an exact support bound for the direction actually queried.
The implementation compares the proposal with this bound exactly for integral
queries and in floating point with a margin of $10^{-9}$ otherwise. Interior
decisions also use a numerical tolerance.

\subparagraph{Why not away steps.}
Away steps~\cite{GuelatMarcotte86,LacosteJulienJaggi15} also restore linear convergence over a
polytope, with a constant depending on its pyramidal width. In our implementation they did not
suffice: on the $12$-gon, the $4\times4$ grid and a random configuration with $d=3$, $m=14$, the
away-step iteration exhausted a cap of $500$ iterations on $61$--$75\%$ of the queries reaching it,
and on the $30$-gon ($n=27$) on almost all of them; the minimum-norm-point method exhausted the same
cap on at most one query in $10^5$. A capped query decides nothing. Accepting it keeps the chain
running but makes it heuristic: an accepted point may lie outside $Q$, and how far depends on the
halfspaces found so far, which change during the run. Small instances, on which the iteration
converges, do not reveal this. The linear rate of these methods degrades with the ratio of the
diameter to the pyramidal width. The pyramidal width equals the facial distance of the
polytope~\cite{LacosteJulienJaggi15,PenaRodriguez19}; in our runs capped queries concentrate on
configurations with interior points or points in special position, whose secondary polytopes are
non-simple and, for random configurations, measurably worse conditioned
(\cref{sec:experiments}).

\subparagraph{Undecided queries.}
The minimum-norm-point method is not immune either. Our implementation therefore resolves a capped
query: it reruns the method with a budget of $20000$ major cycles, returns that verdict, and rejects
the point if it is still undecided. This last rule can reject feasible proposals.
An audit on the hardest configuration we ran (random, $d=3$,
$m=30$, $n=26$; four chains, $25109$ capped queries) shows that accepting capped queries is not an
option: $70\%$ of the capped points were outside $\Sigma(A)$, $29\%$ inside, and $0.7\%$ stayed
undecided after the rerun. \Cref{app:caps} reports distance bounds for the same
configuration. About $0.3\%$ of all proposals in
the audited chains hit the cap and were then found to be outside.
Resolving costs $3$--$4\%$ of the walk time and leaves about
$3\cdot10^{-5}$ of the proposals undecided, which are rejected.

\subparagraph{Reusing work.}
Every oracle answer stays valid for all later queries. We keep the answers found so far, take the
cached vertex $q$ maximizing $\gamma_k^Tq$, and call $\mathcal O_K$ only when no cached vertex
improves the iterate ($\gamma_k^Tq\le\gamma_k^Tx_k$), as in the lazified conditional gradient
of~\cite{BraunPokuttaZink17}; a cached vertex never certifies separation, so correctness is
unaffected. The cache holds $4096$ vertices with least-recently-used replacement, sparing the
initial simplex and the current corral, and each query starts from the corral of the last point
found inside. The halfspaces found so far are kept as well and tested before any iteration. With
these, a chain on the $40$-gon calls the oracle about once every $450$ steps.

\section{Implementation and experiments}
\label{sec:experiments}

\begin{figure}[t]
  \centering
  \includegraphics[width=\linewidth]{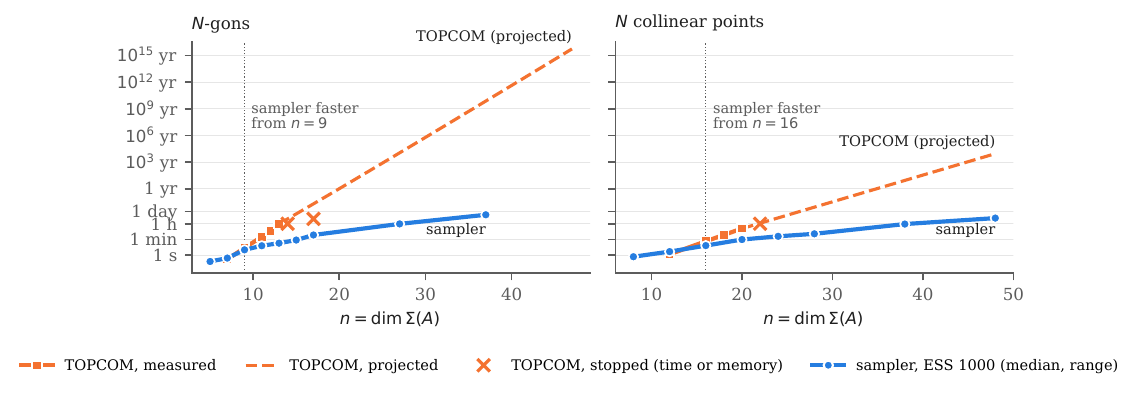}
  \caption{Time for \texttt{TOPCOM} to list the regular triangulations and for the sampler to reach
    an ESS of $1000$, against $n=\dim\Sigma(A)$. \texttt{TOPCOM}: squares measured with a limit of
    $1$\,h; crosses where it stopped, at that limit or, for the $20$-gon, out of $18$\,GB after
    $3.5$\,h; dashed, the vertex count times the time per triangulation at the largest instance
    solved, a projection. Sampler: ball walk without rounding, median and range over four chains
    (two for the $20$-gon), one per core.}
  \label{fig:crossover}
\end{figure}

\subparagraph{Implementation.}
The optimization oracle computes the regular subdivision and accumulates GKZ vectors in exact
integer arithmetic, using \texttt{respol}~\cite{efkp-oracle-ijcga-13} and
\texttt{CGAL}~\cite{CGAL}. It lifts the configuration $A$ itself to $\RR^{d+1}$, rather than
subdividing $m+d$ points in $\RR^{2d+1}$ through the Cayley encoding of~\cite{efkp-oracle-ijcga-13};
this makes a call $3$ times faster for $d=2$ and $30$ times faster for $d=6$, with identical GKZ
vectors; the separation
layer of \cref{sec:practice} uses \texttt{eigen}~\cite{eigen}; the walks are those of
\texttt{volesti}~\cite{volesti}, run unmodified on $Q$ through its convex-body interface. We use
the ball walk (membership only) and, for validation, coordinate- and random-direction hit-and-run
with chords found by bisection. The minimum-norm-point iteration is capped at $\max(500,20n)$
major cycles, and capped queries are resolved as in \cref{sec:practice}. How often the cap is hit
is a property of the polytope (\cref{tab:caps}): never in the runs with an exact reference
($n\le6$); essentially never on $N$-gons and collinear points, whose secondary polytopes are simple,
up to $n=77$ (at most $3\cdot10^{-5}$ per step); about ten times more often per ten dimensions on
grids ($10^{-6}$ per step at $n=22$, $2\cdot10^{-4}$ at $n=46$); and, on random configurations, $20$ to $2000$ times more
often than on grids of similar dimension ($4\cdot10^{-4}$ to $4\cdot10^{-3}$ per step at $n=20$--$37$). This is the
limitation of oracle-only separation that we can measure: on non-simple secondary polytopes the
cost of deciding points near the boundary grows with $n$. On the cube and the grids of \cref{tab:beyond}, at most $3\cdot10^{-6}$ of the
steps end in a rejection, and at most $1.5\cdot10^{-5}$ on the random configurations; with the same
seeds, the median number of steps to an ESS of $1000$ is within $6\%$ of that of chains that accept
capped queries. On $N$-gons and collinear points, where at most $2.6\cdot10^{-5}$ of the walk steps
meet a capped query (\cref{tab:caps}), the unrounded chains of \cref{tab:beyond} and
\cref{fig:crossover} accept capped queries (resolution budget $0$), as do the ablations of
\cref{tab:ablation}.
Times depend on the load of the machine: the same chain, doing identical work, took up to $1.6$
times longer when the machine was busier.
In the volume runs of \cref{sec:exp-volume}, $12$ of $6\cdot10^7$ queries were capped.
All times were measured on one desktop (Intel Core i7-13700), one run per core; the code and data are available at \url{https://github.com/vissarion/sampling_fiber_polytopes} (\cref{app:artifact}).

\subparagraph{Instances and metrics.}
$N$-gons ($a_i=(i,i^2)$; $\Sigma(A)$ is the associahedron, $\mathrm{Cat}(N-2)$ vertices),
$N$ collinear points ($2^{N-2}$ vertices), $k\times l$ grids, cube vertices, products of simplices,
cyclic polytopes, and random sets of $m$ distinct integer points in $\{-6,\ldots,6\}^d$, all kept,
so that interior points occur. Effective sample size (ESS) is computed per coordinate with Geyer's
initial monotone sequence~\cite{Geyer92}, and we report its minimum over the $n$ coordinates.
Cost is reported both in time and in oracle calls, since neither dominates throughout: the oracle
takes $0.4$--$1\%$ of the walk time on $N$-gons and collinear points, where cached vertices answer
almost every query, but $32\%$ on the $5\times5$ grid, $66\%$ on the $4$-cube and $80$--$89\%$ on
random configurations with $d=3,4$, whose chains keep meeting new vertices.

\subparagraph{Correctness.}
The oracle returns exactly the GKZ vector of every regular triangulation listed by
\texttt{TOPCOM} when queried with its heights, on $25$ configurations with $3119$ triangulations
in total (\cref{tab:validation}). For the samples, on $19$ instances whose vertices \texttt{TOPCOM}
lists we compute, by convex hull, the exact centroid and the exact masses of ten random halfspaces,
and add the symmetry identities $\mathbb E[x_i]=\mathbb E[x_{g(i)}]$ for affine automorphisms $g$
of $A$. Each test is a $z$-score with the Monte Carlo standard error $\mathrm{sd}/\sqrt{\mathrm{ESS}}$ of its own
series per chain (the coordinate, the halfspace indicator or the difference $x_i-x_{g(i)}$, each
with its own ESS); chains are pooled by averaging their means, with standard error
$\sqrt{\sum_c\mathrm{se}_c^2}/k$ over $k$ chains.
With four walks per instance and four chains of ESS at least $4000$ per walk, the $1720$ tests have
a Bonferroni threshold of $4.18$ at level $5\%$, and the largest $|z|$ is $3.37$; two of the $76$
rows exceed their row threshold, as about four would by chance, and both pass on rerun with fresh
seeds (\cref{tab:e1}). The potential scale reduction factor is at most $1.001$ throughout.

\subparagraph{Beyond enumeration.}
\texttt{TOPCOM} lists the triangulations of the $16$-gon ($2.67\cdot10^6$) in
$58$ minutes and of $22$ collinear points ($1.05\cdot10^6$) in $17$ minutes, about $1$\,ms each, and
does not finish within an hour from the $17$-gon, $24$ collinear points, the $4\times4$ grid and the
$4$-cube on. Given $12$ hours and $18$\,GB, it runs out of memory first: on the $20$-gon after
$3.5$ hours, having listed $7.1\cdot10^6$ of the $4.8\cdot10^8$ triangulations ($1.5\%$, at
$1.8$\,ms each), and on the $5\times5$ grid after $11$ hours ($4.1\cdot10^6$ listed); on the
$4$-cube it lists $8.9\cdot10^6$ of the $8.8\cdot10^7$ regular triangulations~\cite{HSYY08}
($10\%$) in $12$ hours, using $15$\,GB. Its memory grows with the run, by $1.7$ to $4.6$\,KB per
triangulation listed. The parallel \texttt{mptopcom}~\cite{JordanJoswigKastner18} removes this
memory bottleneck, but it still visits every triangulation, so its total work also grows with
their number. The vertex enumeration of
\texttt{respol} is slower still: it did not finish $14$
collinear points ($4096$ vertices) in $20$ minutes, which \texttt{TOPCOM} lists in about a second.
\Cref{tab:beyond} and \cref{fig:crossover} contrast this with the sampler. The sampler reaches an
ESS of $1000$ before \texttt{TOPCOM} has listed the vertices from $n=9$ on the $N$-gons ($4$\,s
against $7$\,s for the $12$-gon) and from $n=16$ on collinear points ($12$\,s against $38$\,s for
$18$ points). For the families with a closed-form
vertex count we project the enumeration time as the count times the time per triangulation at the
largest instance solved. These are projections, not measurements; the time per triangulation grew
with $n$ in our runs (from $1.3$\,ms on the $16$-gon to $1.8$\,ms on the $20$-gon). For the $4$-cube we use the measured rate of the
$12$-hour run. For the others the
count is unknown, and we report the larger of the number listed by \texttt{TOPCOM} and the number of
distinct vertices the sampler met, a lower bound on it: the implementation answers only costs that
induce a triangulation, perturbing the others, so every answer is a vertex. On the six instances of \cref{tab:beyond}
with symmetries, the four chains pass the
symmetry tests on five (largest $|z|$ between $1.75$ and $2.81$ against thresholds $3.02$--$3.34$;
potential scale reduction at most $1.003$); on the $5\times5$ grid the largest $|z|$ is $3.34$
against $3.14$, a rejection. Four fresh chains with an ESS of at least $4000$ each pass ($|z|\le2.13$), as do two
random-direction hit-and-run chains with an ESS of at least $2000$ ($|z|\le2.18$); pooled, the
largest $|z|$ is $2.45$. We cannot tell the cause of the first rejection; with six instances tested at
level $5\%$, one rejection by chance has probability at most about $26\%$, since the chains of different
instances are independent and each test has level at most $5\%$.

\begin{table}[t]\centering\small
\caption{Sampling far beyond enumeration. Time to an ESS of $1000$, including start-up, tuning and
burn-in but not the ESS diagnostics (``sampler'': median over four chains, one per core; ``rounded'': with
the rounding of \cref{sec:exp-rounding}, one chain, stopped after $5$ hours, except for the
$30$-, $40$- and $50$-gon and $k\Delta_2$, median over four chains), and \texttt{TOPCOM}'s time to list
the vertices: projected where the count is known (including the $20$-gon, on which it ran out of
memory), otherwise measured. Cap policies are described in \cref{sec:experiments}.
$^\ddagger$Median of two chains. $^\S$Out of memory ($18$\,GB).
$^\P$Stopped at the time limit. Achieved ESS shown. --: not run.}
\label{tab:beyond}
\begin{tabular}{lrrrrrr}
\toprule
instance & $d$ & $n$ & vertices & \texttt{TOPCOM} & sampler & rounded \\
\midrule
$40$ collinear & 1 & 38 & $2.7\cdot10^{11}$ & $8.5$ years & $0.9$ h & \\
$50$ collinear & 1 & 48 & $2.8\cdot10^{14}$ & $8.7\cdot10^{3}$ years & $4.3$ h & \\
$20$-gon & 2 & 17 & $4.8\cdot10^{8}$ & $7.1$ days & $0.05$ h$^\ddagger$ & \\
$30$-gon & 2 & 27 & $2.6\cdot10^{14}$ & $1.1\cdot10^{4}$ years & $0.95$ h & $0.2$ h \\
$40$-gon & 2 & 37 & $1.8\cdot10^{20}$ & $7\cdot10^{9}$ years & $10.1$ h & $0.75$ h \\
$50$-gon & 2 & 47 & $1.3\cdot10^{26}$ & $5\cdot10^{15}$ years & & $2.7$ h \\
$5\times5$ grid & 2 & 22 & $\ge4.1\cdot10^6$ & $>11$ h$^\S$ & $0.12$ h & \\
$4$-cube & 4 & 11 & $8.8\cdot10^{7}$ & $4.9$ days & $0.04$ h & \\
random, $m=20$ & 4 & 15 & $\ge1.0\cdot10^6$ & $>1$ h & $0.8$ h & \\
random, $m=25$ & 3 & 21 & $\ge2.4\cdot10^6$ & $>1$ h & $1.7$ h & \\
$4\Delta_2$ & 2 & 12 & $582503$ & $5.4$ min & & $18$ s \\
$5\Delta_2$ & 2 & 18 & $\ge6.2\cdot10^6$ & $>3.8$ h$^\S$ & & $3.4$ min \\
$6\Delta_2$ & 2 & 25 & $\ge3.0\cdot10^5$ & $>1$ h & & $13$ min \\
$7\Delta_2$ & 2 & 33 & $\ge1.1\cdot10^6$ & -- & & $1.0$ h \\
$8\Delta_2$ & 2 & 42 & $\ge1.8\cdot10^6$ & -- & & $3.0$ h \\
\midrule
$80$-gon & 2 & 77 & $7.4\cdot10^{43}$ & $3\cdot10^{33}$ years & & ESS $66^\P$ \\
$6\times6$ grid & 2 & 33 & $\ge8.7\cdot10^5$ & -- & & $0.9$ h \\
$7\times7$ grid & 2 & 46 & $\ge2.6\cdot10^6$ & -- & & $3.8$ h \\
$5$-cube & 5 & 26 & $\ge9.9\cdot10^5$ & -- & & ESS $302^\P$ \\
random, $m=40$ & 2 & 37 & $\ge1.9\cdot10^6$ & -- & & $2.0$ h \\
random, $m=30$ & 3 & 26 & $\ge2.6\cdot10^6$ & -- & & $2.4$ h \\
random, $m=25$ & 4 & 20 & $\ge3.0\cdot10^6$ & -- & & $3.3$ h \\
\bottomrule
\end{tabular}
\end{table}

\subparagraph{The price of the oracle.}
For $40$ collinear points ($n=38$) the $76$ facets of $\Sigma(A)$ are known. With the same walk,
settings and seeds, deciding membership by them instead of the oracle reaches an ESS of $1000$ in
$8$\,s instead of $37$ minutes (median of four rerun chains) and a volume estimate in $14$\,s instead of
$35$ minutes (median of ten). Two of the chains and five of the volume runs are identical with both
methods; the others diverge at a query near the boundary. Not knowing the facets thus costs a
factor of $150$ to $280$ here, while enumerating the $2.7\cdot10^{11}$ vertices is out of reach.

\subparagraph{Triangular-grid benchmarks.}
We write $k\Delta_2$ also for the lattice points of $k$ times
$\Delta_2=\conv\{0,e_1,e_2\}$. The cone over $k\Delta_2$ defines the
affine toric threefold $\mathbb C^3/(\ZZ_k\times\ZZ_k)$. These grids
give a structured test family with non-simple secondary polytopes.
For $k=3$, all ten volume estimates were within $10\%$ of the exact
volume obtained by vertex enumeration and an exact convex hull
(\cref{tab:volume}).

On the larger grids, the rounded sampler reached an ESS of $1000$ in
$18$ seconds for $k=4$, $3.4$ minutes for $k=5$, and $3.0$ hours for
$k=8$ ($n=42$), as reported in \cref{tab:beyond}.
Four further chains per $k=5,\ldots,8$, with stored samples, pass the symmetry tests under the
$S_3$ action on the triangle (largest $|z|$ between $1.30$ and $2.62$ against thresholds
$2.99$--$3.23$; potential scale reduction at most $1.002$). For $k=4,5,6$,
the relative standard deviations of the ten volume estimates,
a measure of repeatability, are $3.9\%$, $4.0\%$ and $8.6\%$ (\cref{tab:volume}).

\subparagraph{Scaling and rounding.}
\label{sec:exp-rounding}
Power-law fits over the tested sizes give exponents between $1.7$ and $2.6$ for
steps per effective sample in the collinear, grid and random families, and $3.1$ for
the $N$-gons. The sampled $N$-gons also elongate, with $\kappa=\sqrt{\lambda_{\max}/\lambda_{\min}}$ of the sample covariance
growing from $1.8$ at $n=7$ to $7.0$ at $n=47$, whereas $\kappa\le2.1$ on all other instances.
\Cref{thm:lj} is not practical, the usual rounding methods for polytopes (minimum-volume ellipsoids,
Lewis weights, barriers) need an inequality description, and rounding from samples is circular. A
cheap rounding uses the oracle directly: map $Q$ by the Cholesky factor of the covariance of the $40n$
oracle answers for $20n$ random directions $\pm u$. The map is affine, so the target distribution is
unchanged; since the per-coordinate ESS is not invariant under linear maps, we always measure it in
the unrounded coordinates. The rounding costs at most $1.5$\,s, cuts the steps per effective sample on
the $N$-gons by $2$ to $5$ (\cref{tab:rounding}), brings their exponent down to $2.5$, and changes
little elsewhere; iterating it does not help, since the oracle answers are not a uniform sample.
The ball-walk radius is tuned by a pilot of $200$ steps to an acceptance rate in $[0.2,0.5]$; chains
that settle near $0.45$ mix up to three times more slowly in time, which is why we report medians.
The
measured $R/\rho_{\rm simp}$ is at most $1150$ on all $27$ instances where we computed it, far below
the worst case of \cref{lem:lattice}.

\subparagraph{Volume.}
\label{sec:exp-volume}
We estimate $\Vol\Sigma(A)$ with the cooling-balls algorithm of
\texttt{volesti}~\cite{ChalkisEmirisFisikopoulos23}, a multiphase Monte Carlo scheme
driven by the ball walk through the same membership interface,
after the oracle rounding above and centred at the mean of $40n$ oracle answers; target error
$\varepsilon=0.1$, walk length $500$, ten independent runs per instance. We use
integral GKZ vectors, with $d!\Vol(\sigma)$ in place of $\Vol(\sigma)$, which scales $\Sigma(A)$ by
$d!$, and normalize volume as in~\cite{Orevkov99}: a fundamental cell of $\ZZ^m\cap\Lin$ has
volume $1$. This is the Euclidean volume divided by the covolume $\sqrt{\det(\hat A\hat A^T)}/g$,
where $\hat A$ is the $(d+1)\times m$ matrix with columns $(1,a_i)$ and $g$ the gcd of its maximal
minors, computed exactly per instance: $g=2$ for the $N$-gons, whose maximal minors are
Vandermonde determinants of three integers, and $g=1$ otherwise. Exact values come from Orevkov's
formula $\Vol\Sigma(A)=2^{N-2}(N-1)^{N-3}/(N-1)!$ for $A=\{0,1,\ldots,N-1\}$~\cite{Orevkov99},
valid for every $N$, and from the convex hull of the vertices listed by \texttt{TOPCOM} for the
$8$-gon and $3\Delta_2$.

Up to $n=28$ the mean estimate is within $1.3$ standard errors of the exact value, and the
scatter of single runs grows from $5$--$7\%$ at $n\le8$ to $11\%$ at $n=28$ (\cref{tab:volume});
$6$ to $10$ of the ten runs are within $10\%$. At $n=38$ only $3$ are: the runs scatter by $16\%$
and their mean is $10\%$ high, about two standard errors. With walk length $20$
the scatter at $n=28$ is $20\%$. In these experiments $\varepsilon$ is an accuracy
target for a finite walk budget. An estimate takes at most four minutes up to $n=18$ and $9$ minutes at $n=28$, where
\texttt{TOPCOM} would need about three days to list the $2.7\cdot10^8$ vertices.

\begin{table}[t]\centering\small
\caption{Volume estimates against exact values: lattice-normalized volume, relative error of the
estimate (mean $\pm$ standard deviation over ten runs) and median time per run on one core,
including bootstrap and rounding; ``in $10\%$'': runs within $10\%$ of the exact value. Exact:
Orevkov's formula (collinear) or \texttt{TOPCOM} and an exact hull. For $k\Delta_2$, $k=4,5,6$:
mean $\pm$ relative standard deviation of the estimates.}
\label{tab:volume}
\begin{tabular}{lrrrrrr}
\toprule
instance & $n$ & vertices & exact & estimate & in $10\%$ & time \\
\midrule
$8$-gon & $5$ & $132$ & $2.56\cdot10^{7}$ & $-0.8\pm4.6\%$ & $9$ & $3$\,s \\
$3\Delta_2$ & $7$ & $1166$ & $1.62\cdot10^{4}$ & $-2.1\pm5.1\%$ & $10$ & $7$\,s \\
$10$ collinear & $8$ & $256$ & $3.37\cdot10^{3}$ & $+2.1\pm7.2\%$ & $8$ & $6$\,s \\
$20$ collinear & $18$ & $2.6\cdot10^{5}$ & $1.18\cdot10^{10}$ & $+0.1\pm8.8\%$ & $8$ & $48$\,s \\
$30$ collinear & $28$ & $2.7\cdot10^{8}$ & $9.27\cdot10^{16}$ & $+1.3\pm11.1\%$ & $6$ & $9.4$\,min \\
$40$ collinear & $38$ & $2.7\cdot10^{11}$ & $9.98\cdot10^{23}$ & $+9.7\pm15.8\%$ & $3$ & $34$\,min \\
\midrule
$4\Delta_2$ & $12$ & -- & -- & $7.93\cdot10^{8}\pm3.9\%$ & -- & $50$\,s \\
$5\Delta_2$ & $18$ & -- & -- & $9.98\cdot10^{14}\pm4.0\%$ & -- & $3.6$\,min \\
$6\Delta_2$ & $25$ & -- & -- & $2.53\cdot10^{22}\pm8.6\%$ & -- & $12$\,min \\
\bottomrule
\end{tabular}
\end{table}

\section{Conclusion}
\label{sec:conclusions}

For fixed $d$ and rational input, we obtain a sampler with exact continuous draws
after preprocessing of polynomial bit complexity, and a randomized algorithm of polynomial
bit complexity for volume approximation. Our numerical implementation reaches instances
where listing the vertices is impractical. One direction is to improve the
membership solver for near-boundary proposals. The global facial distance can grow
when a vertex is added~\cite{PenaWirth26}, so local conditioning is also of interest.
At the GKZ vertex of a regular
triangulation, the incident edge directions, given by flips to regular neighbors,
generate the tangent cone. These directions could help find separating halfspaces.
Another direction is to extend the method to fiber polytopes~\cite{BilleraSturmfels92},
which share the lifting structure. Related polyhedral subdivisions describe value
functions in multistage stochastic linear programming~\cite{Forcier22,fgl-slp-24}.

\bibliographystyle{plainurl}
\bibliography{bibliography}

\section*{AI Statement}
In this work, we used generative AI tools to review and proofread the text of this paper as
well as to help us implement our methods and running experiments. We have also used generative
AI tools to check the correctness of our proofs and improve them. We have reviewed and checked all AI-assisted
work. We take responsibility for the final content of this work, including text, claims, or
artifacts produced with the aid of generative AI tools.

\appendix
\section{Proofs}
\label{app:proofs}

\subparagraph{\Cref{prop:opt}.}
For a triangulation $T$ and $w\in\RR^m$, let $\psi_{T,w}$ be the function on $\conv(A)$ that is
affine on each simplex of $T$ and takes the value $w_i$ at each vertex $a_i$ of $T$; points of $A$
that $T$ does not use play no role. Integrating over a simplex
$\sigma$ gives $\Vol(\sigma)$ times the mean of $w$ over its vertices, so
$\int_{\conv(A)}\psi_{T,w}=w^T\Phimap_T/(d+1)$. Let $g^w$ be the upper envelope of the lifted points
$(a_i,w_i)$. If $w$ is affine on $A$, for instance $w=0$, the lifted points span a single face, the
upper subdivision has the single cell $\conv(A)$, every point is marked, and $\psi_{T,w}=g^w$ for
every $T$. Every graph point of $\psi_{T,w}$ is a convex combination of lifted points, so
$\psi_{T,w}\le g^w$. Equality holds if every simplex of $T$ lies in a cell of the upper
subdivision induced by $w$ and has as vertices only points whose lifts lie on that cell's face of
the upper hull: then $\psi_{T,w}$ and $g^w$ are affine on the simplex and agree at its vertices.
(Using an unmarked point breaks this: for $A=(0,1,2)$ and $w=(0,-1,0)$ the cell $[0,2]$ split at
$1$ gives $\psi<g^w$.) Such triangulations exist: pull the marked points of every cell in one fixed global order. The
pulling triangulation of a cell restricts on each of its faces to the pulling triangulation of that
face in the same order, so cells sharing a face agree on it, and together they triangulate
$\conv(A)$. Integrating gives $w^T\Phimap_T\le w^T\Phimap_{T^w}$ for all $T$ and every such
$T^w$; with $w=c$, and since a linear function on $\conv(S)$ is maximized on $S$, $\Phimap_{T^c}$
maximizes $c$ over $\Sigma(A)$. The upper hull of $(a_i,c_i)$ is the lower hull of $(a_i,-c_i)$, and
its marked points are those of \cref{prop:opt}. For fixed $d$, the lifted hull and its compatible triangulation have polynomial
size and are computed in polynomial bit complexity on rational inputs. Let $q$ be the
product of the coordinate denominators of $A$. Its encoding length is $O(mdL)$, since $L$ bounds the bitsize of
each coordinate denominator.
Every simplex contribution multiplied by $d!q^d$ is an integer determinant,
so summing the polynomially many contributions gives GKZ coordinates of
polynomial encoding length.

\subparagraph{\Cref{lem:interior}.}
Maintain GKZ vectors spanning, relative to $v_0$, a subspace $E\subsetneq\Lin$. For $u\in\Lin\cap
E^\perp\setminus\{0\}$, the function $u^Tx$ is non-constant on $\Sigma(A)$ but constant on $v_0+E$,
so one of $\mathcal O(u),\mathcal O(-u)$ lies off $v_0+E$ and raises $\dim E$.
For rational $A$, Gaussian elimination on the affine constraints and the
known vertex differences computes such a rational $u$ in polynomial bit complexity.
After $n$ steps,
$x_0$ is a strictly positive combination of affinely spanning points of $\Aff$, hence in
$\relint\Sigma(A)$, and the inradius bound of a simplex around its barycenter gives the ball.

\subparagraph{Affine hull.}
Each $d$-simplex has $d+1$ vertices and the simplices of $T$ tile $\conv(A)$, so
$\mathbf 1^T\Phimap_T=\sum_\sigma(d+1)\Vol(\sigma)=(d+1)V$; with
$\sum_{a_i\in\sigma}a_i=(d+1)\,\mathrm{bary}(\sigma)$ and
$\int_\sigma x\,dx=\Vol(\sigma)\,\mathrm{bary}(\sigma)$, also
$\sum_i(\Phimap_T)_ia_i=(d+1)\int_{\conv(A)}x\,dx$. Both right-hand sides are independent of $T$.
That $\dim\Sigma(A)=m-d-1$ is classical~\cite{GeKaZe94,LoRaSa08}.

\subparagraph{\Cref{lem:outer}.}
The simplices of $T$ containing $a_i$ have disjoint interiors in $\conv(A)$, so
$0\le(\Phimap_T)_i\le V$.

\subparagraph{Model.}
The walk counts exact real arithmetic and comparisons, with exact uniform
draws from the starting ball, the direction sphere, and $[0,1]$ as primitives.
Only oracle queries are rounded to dyadic rationals. A finitely encoded output
has total-variation distance $1$ from continuous uniform when $n>0$.
The weak membership oracle with tolerance $\epsilon$ decides rational queries
correctly at distance greater than $2\epsilon$ from the boundary.

\begin{lemma}[sampling a rounded oracle body]\label{lem:rounded}
Let $K\subset\RR^n$ be a convex body with $B(0,r)\subseteq K\subseteq B(0,R)$, given by a weak
membership oracle, and $\delta\in(0,1)$. Hit-and-run started from the uniform distribution on
$B(0,r)$, with chords computed by binary search with the oracle, returns
a point within total-variation distance $\delta$ of uniform after $k$ steps.
Here $M_0=(R/r)^n$, and $k$ is an integer at least
$10^{10}n^2(R/r)^2\ln(4M_0/\delta)$ and within a constant factor of it.
Write $\pi$ for the uniform distribution on $K$. Each step uses
$O(\log(R/\eta))$ oracle calls with tolerance $\epsilon=\eta sr/(48R^2)$, where
$s=\delta r/(4kM_0n)$ and $\eta=\delta s/(8k)$. The number of queries per step and the precision in bits
relative to $R$ are polynomial in $n$, $\log(R/r)$ and $\log(1/\delta)$.
\end{lemma}

\begin{proof}
\emph{Mixing.} The start has density at most $\Vol K/\Vol B(0,r)\le M_0$ with respect to $\pi$, so
by~\cite[Thm.~1.1]{LV06} exact hit-and-run is within $\delta/2$ of $\pi$ after $k$ steps; since
$\pi$ is stationary, the exact chain has density at most $M_0$ at every step.
\emph{Safe chords.} For a trial point $y$, query the oracle at a rational point within
$\epsilon$ of $(1+e/r)y$, where $e=3\epsilon$. If the oracle accepts, $(1+e/r)y$ is within $e$ of
$K$. By convexity and $B(0,r)\subseteq K$, we have $K+B(0,e)\subseteq(1+e/r)K$, so $y\in K$.
Starting from the feasible state $x$, bisect $[0,2R]$ separately along each of the two opposite
directions, advancing the lower endpoint only on acceptance. Use the segment between the two
feasible endpoints, staying at $x$ if it has zero length.

For the accuracy bound, suppose $x$ has distance at least $s$ to $\partial K$. In direction $u$,
let $p=x+t^*u$ be the exit point, $t^*\le2R$. For $0\le t\le t^*-\eta/2$ the trial point
$y=x+tu$ has distance at least $(t^*-t)s/t^*\ge\eta s/(4R)$ to $\partial K$, by convexity of
$\conv(B(x,s)\cup\{p\})\subseteq K$. Scaling and rounding move $y$ by at most $eR/r+\epsilon$,
and $eR/r+3\epsilon\le\eta s/(8R)$. The oracle therefore accepts every such trial. The upper
end of the bisection bracket stays at least $t^*-\eta/2$, so stopping at bracket width
$\eta/2$ yields a feasible endpoint within $\eta$ of $p$; likewise in the opposite direction.
\emph{Coupling.} Couple each implemented step with the exact step from the same point and
direction, maximally on the chord. If $x$ has distance at least $s$ to $\partial K$, the chord has
length at least $2s$, and for $\eta\le s/2$ the uniform distributions on the exact and the computed
chord differ by at most $2\eta/s$ in total variation, the probability that the coupled steps
differ. A $\pi$-uniform point lies within $s$ of $\partial K$ with probability at most
$1-(1-s/r)^n\le ns/r$, because $K\supseteq(1-s/r)K+(s/r)B(0,r)$, so an $M_0$-warm one with
probability at most $M_0ns/r$. The coupling fails within $k$ steps with probability at most
$k(M_0ns/r+2\eta/s)\le\delta/2$ for the stated $s$ and $\eta$, and the output is within $\delta$ of
$\pi$.
\end{proof}

\subparagraph{\Cref{thm:main}.}
The rational chart and ball bounds above have polynomial encoding length.
The vertices of $Q$ have polynomial encoding length, so $Q$ has a
polynomial facet encoding bound~\cite[Lemma~(6.2.4)]{Grotschel88}.
Strong optimization gives strong separation, and hence exact membership,
at rational points in polynomial bit complexity~\cite[Thm.~(6.4.9)]{Grotschel88}.
We apply GLS to $Q/R_0\subseteq B(0,1)$. 
For an exterior query $(y,\tau)$,
round the $\ell_\infty$-normalized separator to dyadic coordinates
within $\tau/[n(1+\|y\|_\infty)]$, while preserving its unit norm. 
This gives
a valid weak-separation reply of polynomial bitsize in the query
length. Composing the map from \cite[Cor.~(4.6.8)(a)]{Grotschel88}
with the rescaling gives a rational affine map $\Phi$ satisfying
$B(0,r')\subseteq\Phi(Q)\subseteq B(0,1)$, where
$r'=1/[(n+1)\lceil\sqrt n\rceil]$.

 The preprocessing has polynomial bit complexity.
To decide a rational query $z$, test $\Phi^{-1}(z)$ in $Q$.
Its encoding length is polynomial in $m$, $L$, and that of $z$.

In \cref{lem:rounded}, take $r=r'$ and $R=1$. Then $k=O(n^5B)$ and
$\log(1/\eta),\log(1/\epsilon)=O(B)$. An integer upper bound for $k$ within
a constant factor is obtained by doubling, using a base-two upper bound
on the logarithm. This gives $O(B)$ queries per step. Bisection against
dyadic thresholds rounds each bounded coordinate in $O(B)$ comparisons
to a rational with $O(B)$ bits. Thus both the number of real operations and the total bit
cost of rational oracle evaluations are polynomial in their respective
input parameters. Finally, $z\mapsto x_0+U\Phi^{-1}(z)$ is an affine
bijection onto $\Sigma(A)$ with constant Jacobian, so it preserves
uniformity and total variation.

\section{Capped queries}
\label{app:caps}

\begin{table}[h]\centering\small
\caption{Capped minimum-norm-point queries per walk step (ball walk, cap $\max(500,20n)$, counted
before any resolution), by family and $n$, with two properties of small instances of the same family: the share
of non-simple vertices of $\Sigma(A)$ (vertices on more than $n$ facets) and an upper bound on the
facial distance $\delta$ relative to the diameter $D$ (minimum over vertices and facets).}
\label{tab:caps}
\setlength{\tabcolsep}{4pt}
\begin{tabular}{lp{2.0cm}p{2.2cm}p{6.6cm}}
\toprule
family & non-simple vertices & $\delta/D\le$ & capped per step at $n$ \\
\midrule
$N$-gons & $0\%$ ($n\le7$) & $6.5\cdot10^{-3}$ ($n=7$) & $0$ ($\le17$), $3\cdot10^{-7}$ ($27$), $1.2\cdot10^{-6}$ ($47$), $2.4\cdot10^{-5}$ ($77$) \\
collinear & $0\%$ ($n\le7$) & $5.4\cdot10^{-3}$ ($n=8$) & $0$ ($\le24$), $10^{-7}$ ($28$), $4\cdot10^{-6}$ ($38$), $2.6\cdot10^{-5}$ ($48$) \\
grids & $10\%$ ($3\times3$) & $1.4\cdot10^{-2}$ ($n=6$) & $10^{-6}$ ($22$), $1.5\cdot10^{-5}$ ($33$), $2\cdot10^{-4}$ ($46$) \\
cube vertices & -- & -- & $8\cdot10^{-7}$ ($11$), $8\cdot10^{-6}$ ($26$) \\
$k\Delta_2$ & $18\%$ ($k=3$) & $6.3\cdot10^{-3}$ ($n=7$) & $0$ ($12$), $1.1\cdot10^{-6}$ ($18$), $10^{-6}$ ($25$), $1.5\cdot10^{-5}$ ($33$), $10^{-4}$ ($42$) \\
random & $12$--$22\%$ & $1.3\cdot10^{-4}$--$3.8\cdot10^{-3}$ & $d=3$: $6\cdot10^{-7}$ ($10$), $4\cdot10^{-4}$ ($21$), $4\cdot10^{-3}$ ($26$); $d=4$: $1.6\cdot10^{-5}$ ($15$), $1.7\cdot10^{-3}$ ($20$); $d=2$: $7\cdot10^{-4}$ ($37$) \\
\bottomrule
\end{tabular}
\end{table}

\subparagraph{Distances.} On the random configuration with $d=3$, $m=30$ ($20$ minutes, $714$ capped
queries during the walk, rounded coordinates, ball radius $0.66$), the rerun certified $519$ capped
points outside at distance at least $5.7\cdot10^{-4}$ (median; $90\%$ below $2.7\cdot10^{-3}$,
maximum $1.1\cdot10^{-2}$), found $189$ inside at depth at most $9\cdot10^{-3}$ (median), and left
$6$ undecided within $1.3\cdot10^{-2}$ of the body. The global
facial distance does not explain the whole pattern: on $N$-gons and collinear points ($n=5$--$8$)
$\delta/D$ shrinks by a factor of about $0.6$ per dimension, yet $N$-gons hit the cap on only $2.4\cdot10^{-5}$ of the steps at $n=77$,
less than grids at $n=46$, so the conditioning of the faces near the walk matters, not the worst face.

\section{Validation tables}
\label{app:tables}

\begin{table}[h]\centering\small
\caption{The optimization oracle against \texttt{TOPCOM}: number of regular triangulations
(\texttt{TOPCOM}), how many of their GKZ vectors the oracle returns exactly when queried with the
\texttt{TOPCOM} heights, and the number of vertices found by \texttt{respol}'s enumeration. The
oracle also maximized $200$ random integer costs on every row.}
\label{tab:validation}
\setlength{\tabcolsep}{3.5pt}
\begin{tabular}{lcccccc}
\toprule
configuration & $(m,d)$ & $n$ & closed form & \texttt{TOPCOM} & oracle & \texttt{respol} \\
\midrule
$4$- to $8$-gon & $(4..8,2)$ & $1..5$ & $\mathrm{Cat}(N-2)$ & $2,5,14,42,132$ & all & all \\
$4$ to $7$ collinear & $(4..7,1)$ & $2..5$ & $2^{N-2}$ & $4,8,16,32$ & all & all \\
$3$-cube vertices & $(8,3)$ & $4$ & $74$ & $74$ & $74$ & $74$ \\
$\Delta_1\times\Delta_2$, $\Delta_2\times\Delta_2$ & $(6,3),(9,4)$ & $2,4$ & $6,108$ & $6,108$ & all & all \\
$\{1,2,4,6\}$; square and centre & $(4,1),(5,2)$ & $2,2$ & -- & $4,3$ & all & all \\
$3\times3$, $2\times4$ grids & $(9,2),(8,2)$ & $6,5$ & -- & $387,106$ & all & all \\
cyclic $C(7,3)$ & $(7,3)$ & $3$ & -- & $25$ & $25$ & $25$ \\
$8$ random & $(8..9,2..4)$ & $3..6$ & -- & $43$ to $805$ & all & all \\
\bottomrule
\end{tabular}
\end{table}

\begin{table}[h]\centering\small
\caption{Sample correctness against exact values: largest $|z|$ over the tests of each row (exact
centroid, ten halfspace masses, symmetry identities) for the ball walk, the ball walk after
rounding, and coordinate- and random-direction hit-and-run; ``thr'' is the Bonferroni threshold of
the row at level $5\%$. Four chains per entry, ESS at least $4000$ each. $^\dagger$Above the
threshold; passes on rerun with fresh seeds ($1.10$ and $1.55$).}
\label{tab:e1}
\begin{tabular}{lrrrrrrrr}
\toprule
instance & $n$ & vertices & tests & ball & rounded & CDHR & RDHR & thr \\
\midrule
$5$-gon & $2$ & $5$ & $17$ & $2.12$ & $2.25$ & $0.90$ & $1.95$ & $2.97$ \\
$6$-gon & $3$ & $14$ & $19$ & $1.36$ & $1.69$ & $2.18$ & $0.81$ & $3.01$ \\
$7$-gon & $4$ & $42$ & $20$ & $2.07$ & $1.11$ & $2.25$ & $1.45$ & $3.02$ \\
$8$-gon & $5$ & $132$ & $22$ & $2.11$ & $1.36$ & $1.83$ & $2.20$ & $3.05$ \\
$4$ collinear & $2$ & $4$ & $16$ & $2.67$ & $3.03^{\dagger}$ & $1.13$ & $1.93$ & $2.96$ \\
$5$ collinear & $3$ & $8$ & $17$ & $1.21$ & $1.75$ & $2.08$ & $0.75$ & $2.97$ \\
$6$ collinear & $4$ & $16$ & $19$ & $1.99$ & $1.69$ & $1.63$ & $1.46$ & $3.01$ \\
$7$ collinear & $5$ & $32$ & $20$ & $1.84$ & $1.15$ & $1.33$ & $2.21$ & $3.02$ \\
$8$ collinear & $6$ & $64$ & $22$ & $2.01$ & $2.07$ & $2.57$ & $1.77$ & $3.05$ \\
$3$-cube vertices & $4$ & $74$ & $42$ & $1.17$ & $2.00$ & $3.02$ & $1.91$ & $3.24$ \\
$\Delta_1\times\Delta_2$ & $2$ & $6$ & $29$ & $1.80$ & $1.39$ & $1.30$ & $2.38$ & $3.13$ \\
$\Delta_2\times\Delta_2$ & $4$ & $108$ & $43$ & $1.98$ & $0.89$ & $2.80$ & $2.61$ & $3.25$ \\
$2\times4$ grid & $5$ & $106$ & $26$ & $1.36$ & $3.37^{\dagger}$ & $2.10$ & $1.35$ & $3.10$ \\
$3\times3$ grid & $6$ & $387$ & $28$ & $1.42$ & $2.72$ & $2.76$ & $1.58$ & $3.12$ \\
cyclic $C(7,3)$ & $3$ & $25$ & $17$ & $2.46$ & $1.00$ & $2.37$ & $0.86$ & $2.97$ \\
random $(8,2)$ & $5$ & $160$ & $18$ & $1.92$ & $2.52$ & $1.46$ & $1.28$ & $2.99$ \\
random $(9,2)$ & $6$ & $484$ & $19$ & $1.31$ & $2.32$ & $1.91$ & $1.66$ & $3.01$ \\
random $(8,3)$ & $4$ & $120$ & $18$ & $1.85$ & $2.13$ & $0.76$ & $1.44$ & $2.99$ \\
random $(8,4)$ & $3$ & $41$ & $18$ & $2.87$ & $1.71$ & $1.58$ & $0.99$ & $2.99$ \\
\bottomrule
\end{tabular}
\end{table}

\FloatBarrier
\section{Ablations and rounding}
\label{app:ablations}
\Cref{tab:ablation} switches off one ingredient of the default sampler at a time, and \cref{tab:rounding}
gives the measurements behind the rounding results of \cref{sec:exp-rounding}.

\begin{table}[h]\centering\small
\caption{Ablations, $300$\,s per variant on one core: ESS per second relative to the default
(minimum-norm-point separation with cached vertices and warm start, ball walk), oracle calls per
walk step, and the fraction of separation queries that exhausted the cap of $500$ iterations.}
\label{tab:ablation}
\begin{tabular}{lrrrrrrrrr}
\toprule
 & \multicolumn{3}{c}{$12$-gon} & \multicolumn{3}{c}{$4\times4$ grid} & \multicolumn{3}{c}{random $(14,3)$} \\
variant & rel. & calls & capped & rel. & calls & capped & rel. & calls & capped \\
\midrule
default          & $1$     & $0.000$ & $0$     & $1$     & $0.016$ & $0$     & $1$     & $0.058$ & $0.0\%$ \\
no warm start    & $0.61$  & $0.000$ & $0$     & $0.64$  & $0.017$ & $0$     & $0.87$  & $0.059$ & $0.0\%$ \\
no cache         & $0.061$ & $1.42$  & $0$     & $0.062$ & $2.77$  & $0$     & $0.048$ & $2.57$  & $0$ \\
away-step FW     & $0.030$ & $0.006$ & $61\%$  & $0.030$ & $0.104$ & $75\%$  & $0.057$ & $0.142$ & $68\%$ \\
coordinate HR    & $0.18$  & $0.007$ & $0$     & $0.23$  & $0.42$  & $0$     & $0.013$ & $4.21$  & $0.0\%$ \\
random-dir.\ HR  & $0.14$  & $0.006$ & $0$     & $0.21$  & $0.29$  & $0$     & $0.018$ & $4.04$  & $0.0\%$ \\
\bottomrule
\end{tabular}
\end{table}

\begin{table}[h]\centering\small
\caption{Oracle rounding: walk steps and seconds per effective sample, without and with one round.
Ball walk, one chain per core. Mean over $3$, $2$ and $1$ chains for the $20$-, $30$- and
$40$-gon and one chain for $40$ collinear points, each pair under the same conditions, to an ESS of
$500$ ($300$ for the $40$-gon) or a cap of $20$ minutes ($45$ for the $40$-gon and $40$ collinear
points); $50$-gon: one unrounded chain, stopped after $3$ hours at ESS $406$, against the median of
four rounded chains run alongside it.}
\label{tab:rounding}
\begin{tabular}{lrrrrrrr}
\toprule
instance & $n$ & $\kappa$ & \multicolumn{2}{c}{steps / ESS} & \multicolumn{2}{c}{seconds / ESS} & speed-up \\
 & & & none & rounded & none & rounded & \\
\midrule
$20$-gon       & $17$ & $3.4$ & $2177$   & $1029$  & $0.104$ & $0.079$ & $1.3$ \\
$30$-gon       & $27$ & $4.8$ & $11050$  & $2821$  & $2.35$  & $0.63$  & $3.7$ \\
$40$-gon       & $37$ & $6.0$ & $30105$  & $6708$  & $10.1$  & $2.88$  & $3.5$ \\
$50$-gon       & $47$ & $7.0$ & $56910$  & $11512$ & $26.2$  & $9.46$  & $2.8$ \\
$40$ collinear & $38$ & $1.8$ & $5026$   & $4876$  & $2.68$  & $2.28$  & $1.2$ \\
\bottomrule
\end{tabular}
\end{table}

\FloatBarrier
\section{Code and data}
\label{app:artifact}
The archive attached to release \texttt{arxiv-v1} of \url{https://github.com/vissarion/sampling_fiber_polytopes} contains the code that produced every experiment, frozen at the version
used for the paper: the sampler and volume estimator (\texttt{sample\_run}, \texttt{volume\_run}),
\texttt{respol} with the direct lifting oracle, the configurations and their symmetries, the job
lists with every command line and seed, a runner that executes a job list one job per core, and
the output of every run (one JSON line with settings, times per stage and counters of the
separation layer). Its \texttt{README} maps each table and figure to its job list, results and
analysis script. \texttt{volesti} (used unmodified, at a stated commit of its public
repository), \texttt{CGAL}, \texttt{Boost}, \texttt{GMP}, \texttt{MPFR}, \texttt{Eigen} and the LEDA Free
Edition, which we may not redistribute, are obtained separately.
\texttt{TOPCOM}~1.1.2 and \texttt{cddlib} are needed only for the enumeration baselines and the
validation. The sample files (several GB) are not included; rerunning a job with its seed
regenerates them.

\end{document}